\documentclass[journal]{IEEEtran}
\usepackage{amsmath,amssymb,amsfonts}
\usepackage{graphicx}
\usepackage{booktabs}
\usepackage{siunitx}
\usepackage{cite}
\usepackage[hidelinks]{hyperref}
\usepackage{xcolor}
\usepackage{acronym}
\usepackage{tikz}
\usetikzlibrary{positioning,arrows.meta,calc}
\usepackage{amsthm}
\usepackage{algorithm}
\usepackage{algpseudocode}
\acrodef{3GPP}{3rd Generation Partnership Project}
\acrodef{MDT}{minimization of drive tests}
\acrodef{GNSS}{global navigation satellite system}
\acrodef{RSRP}{reference signal received power}
\acrodef{RSRQ}{reference signal received quality}
\acrodef{TA}{timing advance}
\acrodef{PHR}{power headroom report}
\acrodef{ECGI}{evolved universal terrestrial radio access network cell global identifier}
\acrodef{PU}{positive-unlabeled}
\acrodef{SCAR}{selected completely at random}
\acrodef{RMSE}{root mean square error}
\acrodef{CI}{confidence interval}
\acrodef{LTE}{long term evolution}
\acrodef{NR}{new radio}
\acrodef{DT}{drive test}
\acrodef{eNB}{evolved NodeB}
\acrodef{HGB}{histogram-based gradient boosting}
\acrodef{FRC}{fingerprint relocalization consistency}
\acrodef{DRL}{deep reinforcement learning}

\graphicspath{{figures/}}

\begin{document}

\title{Reliability-Aware Filtering of MDT Measurements via Positive-Unlabeled Learning for Accurate Cellular Coverage Maps}

\author{Lorenzo~Mario~Amorosa,~\IEEEmembership{Member,~IEEE},~%
        Giuliano~Muratore,~%
        Davide~Micheli,\\%
        Luca~De~Nardis,~\IEEEmembership{Member,~IEEE},~%
        and~Roberto~Verdone,~\IEEEmembership{Senior Member,~IEEE}%
\thanks{(Corresponding author: Lorenzo Mario Amorosa.)}%
\thanks{L.~M.~Amorosa and R.~Verdone are with the Department of Electrical, Electronic and Information Engineering (DEI) ``Guglielmo Marconi'', University of Bologna, Bologna, Italy, and also with CNIT/WiLab -- National Wireless Communication Laboratory, Bologna, Italy (e-mail: lorenzomario.amorosa@unibo.it; roberto.verdone@unibo.it).}%
\thanks{G.~Muratore is with CNIT/WiLab -- National Wireless Communication Laboratory, Bologna, Italy (e-mail: giuliano.muratore1@gmail.com).}%
\thanks{D.~Micheli is with TIM Telecom Italia, Rome, Italy (e-mail: davide.micheli@gmail.com).}%
\thanks{L.~De~Nardis is with the Department of Information Engineering, Electronics and Telecommunications, Sapienza University of Rome, Rome, Italy, and also with CNIT/WiLab -- National Wireless Communication Laboratory, Bologna, Italy (e-mail: luca.denardis@uniroma1.it).}}

\markboth{}{Amorosa \MakeLowercase{\textit{et al.}}: Reliability-Aware Filtering of MDT Measurements}

\maketitle

\begin{abstract}
Coverage maps drive the planning and optimization of mobile networks; \ac{MDT} lets operators build them from terminal measurements. Only a small fraction of \ac{MDT} reports carries a \ac{GNSS} position with its accuracy; the others carry positions of unknown quality. With two city-scale \ac{LTE} datasets and an independent scanner campaign, we show that maps built from all reports are distorted in opposite ways. Relative to accurately positioned reports, inaccurate \ac{GNSS} positions underestimate the \ac{RSRP} by 1 to 4~dB, whereas sessions that never obtain a \ac{GNSS} position overestimate it by about 2.5~dB, increasingly with terminal speed, revealing position errors. We cast the recovery of reliably positioned reports as \ac{PU} learning with accurately positioned reports as positives, so that the network learns, without manual labels, which of its measurements to trust. Geo-radio consistency features check each reported position against the radio conditions that these positives observe there. With parameters tuned on another day, the method covers 66\% more pixel-cell map entries than \ac{GNSS}-only filtering and, on their common entries, reduces the \ac{RMSE} against the scanner by 0.67~dB.
\end{abstract}


\acresetall
\section{Introduction}\label{sec:intro}
Coverage maps are widely used in mobile network operation to plan sites and frequency layers, tune antenna tilts and transmit powers, locate the coverage holes behind customer complaints, and demonstrate compliance with license obligations. In Italy, for instance, the \SI{700}{MHz} licensees must collectively cover \SI{99.4}{\percent} of the population~\cite{agcom2018_231}; in Europe, regulators recommend consumer coverage maps at \SI{100}{m} resolution or finer, and 29 of 33 national regulators verify coverage with their own field measurements~\cite{berec2018coverage}. Refreshing such maps through \acp{DT} is costly and slow, as every update requires vehicles, equipment, and staff.

The \ac{3GPP} introduced \ac{MDT} to replace part of these campaigns with measurements from commercial terminals~\cite{3gpp37320,hapsari2012mdt}. In immediate \ac{MDT}, connected terminals report measurements; in logged \ac{MDT}, idle terminals store them for later upload. A metropolitan network collects terabytes of measurement records per week~\cite{ray2016localization}. \ac{MDT} data already feed automated coverage estimation~\cite{qureshi2020mdt}, fault diagnosis~\cite{riaz2022hydra}, \ac{DRL}-based optimization of antenna tilts~\cite{skocaj2022comcom} and uncertainty-aware generative models of mobile data~\cite{skocaj2024gumble}, within the evolution toward cognitive network management, in which learning-based functions perceive the network state from monitoring data and adapt the network to it~\cite{mwanje2018tccn,eller2025tccn}. Their decisions are only as reliable as these data, and all of them attribute each measurement to the position reported by the terminal.

That position, however, comes from mechanisms the operator neither controls nor observes (Section~\ref{sec:mdt-gnss}). To save energy, terminals keep their \ac{GNSS} receiver off most of the time~\cite{kjaergaard2012power} and otherwise report fused or network-based estimates, with errors ranging from tens of meters with Wi-Fi to more than one kilometer without~\cite{nedelkov2020nlp,chun2025nlp}. The accuracy of the reported position is known only for \ac{GNSS} positions, which carry an uncertainty ellipse and are a small minority of reports (Section~\ref{sec:res-data}). Operators thus face a dilemma: keeping only reports with an accurate \ac{GNSS} position, or shortly after one, yields trustworthy but sparse maps~\cite{sanchezmartin2023tmc}; keeping all reports yields dense maps of unknown accuracy. This paper addresses two questions: how and why are maps built from all \ac{MDT} reports distorted, and can reliably positioned reports be recovered among those without an uncertainty ellipse, to obtain maps both dense and trustworthy?

The first question cannot be answered with \ac{MDT} data alone: comparing subsets of reports reveals that they differ, but not which is correct. We therefore use an independent reference, a campaign with a professional network scanner with synchronous and accurate positions and \ac{RSRP} measurements, carried out in the same city and, for one session, on the same day as the \ac{MDT} data. Since scanner and terminals measure \ac{RSRP} with different antennas and in different conditions, the scanner is a relative reference: all maps are compared with it after removing one common offset.

The second question is a learning problem with a peculiar labeling. Reports with an accurate \ac{GNSS} position are reliable positives; all others are unlabeled, since some are wrongly positioned but many are correct, e.g., those of static terminals or computed shortly after a \ac{GNSS} measurement. Without reliable negatives, a standard binary classifier cannot be trained; \ac{PU} learning~\cite{elkan2008pu,bekker2020pu} instead learns from labeled positives and unlabeled samples, here all the remaining reports.

The resulting filter is a learning component of the network data chain: it perceives each report through radio features that the network already collects, learns what a reliably positioned report looks like from the \ac{GNSS}-accurate reports that the network keeps receiving, and decides which reports enter the coverage maps and the planning and optimization functions that use them. Since the network produces its labels, the filter can be retrained on fresh data as the network evolves, without manual annotation; the scanner campaign is needed only for validation.

\begin{table*}[t]
\centering
\caption{Comparison with representative related work.}\label{tab:related}
\setlength{\tabcolsep}{5pt}
\begin{tabular}{@{}lccccc@{}}
\toprule
Work & Recovers reports & No assumed & No session/trace & Independent & Map-level \\
 & without GNSS & error model & reconstruction & reference & error metrics \\
\midrule
Bin-width optimization~\cite{qureshi2019binwidth} & uses all$^a$ & -- & \checkmark & -- & \checkmark \\
Trace-based heuristic filtering~\cite{sanchezmartin2023tmc} & partly$^b$ & \checkmark & -- & partly$^c$ & \checkmark \\
Trace anomaly detection~\cite{sanchezmartin2025ojvt} & \checkmark & \checkmark & -- & -- & -- \\
Uncertain-input kriging, Gaussian processes~\cite{braham2016spatial,muppirisetty2016spatial,zhen2022gppu} & uses all$^a$ & -- & \checkmark & -- & \checkmark \\
Record geolocation~\cite{ray2016localization,margolies2017nbl,zhu2021sequential} & \checkmark$^d$ & \checkmark & partly & positions & -- \\
\textbf{This work} & \checkmark & \checkmark & \checkmark & \checkmark & \checkmark \\
\bottomrule
\multicolumn{6}{@{}l}{\footnotesize $^a$Uses all reports under an assumed positioning-error model. $^b$Keeps reports without accuracy information logged up to one minute after a GNSS position.}\\
\multicolumn{6}{@{}l}{\footnotesize $^c$A single walk trace with GNSS always on is used as ground truth. $^d$Re-estimates the position instead of validating the reported one.}
\end{tabular}
\end{table*}

The main contributions of this paper are the following.
\begin{itemize}
  \item We characterize, against an independent scanner reference, the distortion of coverage maps built from all \ac{MDT} reports. Relative to accurately positioned reports, \ac{GNSS} positions with an uncertainty larger than \SI{5}{m} underestimate \ac{RSRP} by 1 to \SI{4}{dB}, while reports from sessions that never obtain a \ac{GNSS} position, the vast majority, overestimate it by about \SI{2.5}{dB}. This overestimation grows with the terminal speed, a dependence absent for accurately positioned reports and impossible for the radio field.
  \item We formulate the selection of reliably positioned reports as \ac{PU} learning, with geo-radio consistency features that compare the serving cell, the \ac{TA} distance and the neighbor cells of each report with those observed by \ac{GNSS}-accurate reports at the reported position, without any \ac{GNSS}-derived input. The filter thus learns from labels that the network produces itself.
  \item We evaluate the method against the scanner reference, tuning all parameters on one day of data and reporting results on a different day, with confidence intervals that account for spatial correlation. Baselines are \ac{GNSS}-accuracy filtering, including the trace-based rule of~\cite{sanchezmartin2023tmc}, fingerprint-based relocalization, one-class novelty detection, kinematic plausibility checks, and ablated variants.
  \item Compared with \ac{GNSS}-only filtering, the method provides coverage estimates for \SI{66}{\percent} more pixel-cell map entries, with a lower error and without altering the reference level. It transfers across days without retraining, introduces no bias toward outdoor or strong-signal measurements, and is light enough to run as a data-validation stage in the \ac{MDT} collection chain. %The code is released as open source.\footnote{\url{https://github.com/Lostefra/mdt-reliability-filter}} % For now code is not open, as per TIM
\end{itemize}
Section~\ref{sec:related} reviews related work and Section~\ref{sec:mdt} describes \ac{MDT} data; Sections~\ref{sec:problem} and~\ref{sec:method} present the problem and method, Sections~\ref{sec:setup} and~\ref{sec:results} the setup and results, and Sections~\ref{sec:discussion} and~\ref{sec:conclusion} discuss and conclude.

\section{Related Work}\label{sec:related}

Besides the uses recalled in Section~\ref{sec:intro}~\cite{hapsari2012mdt,qureshi2020mdt,riaz2022hydra,skocaj2022comcom,skocaj2024gumble}, \ac{MDT} reports support anomaly-based cell-outage detection~\cite{zoha2015drcn}, interference analysis~\cite{micheli2019interf} and indoor/outdoor classification~\cite{muratore2026access}. These works take the reported positions at face value or keep only reports with an uncertainty ellipse, so any positioning distortion propagates to their decisions. Learning-based fault management in self-organizing networks, e.g., sleeping-cell detection from imbalanced measurements~\cite{zhang2021sleeping}, likewise depends on the quality of its training measurements. Studies on crowdsourced measurements address sample sufficiency~\cite{wamser2021valid}, the sample density needed by regression maps, treating position errors at most as random noise to be averaged out~\cite{tripkovic2021cluster}, fine-grained radio-map reconstruction~\cite{li2022supreme}, and informative-sample selection for base-station localization~\cite{li2017crowdrss}, but not the validity of the attached positions.

The impact of positioning errors on \ac{MDT} coverage estimation has been addressed in three ways. Qureshi and Imran~\cite{qureshi2019binwidth} derive the bin width that minimizes the coverage estimation error for a known, homogeneous positioning error. S\'anchez-Mart\'in \emph{et al.}~\cite{sanchezmartin2023tmc} show on one week of commercial logged \ac{MDT} data that a heuristic, trace-based filter, keeping the reports with a \ac{GNSS} uncertainty below \SI{20}{m} and those logged within one minute after such a position, improves the maps, but retains only \SI{8}{\percent} of the samples and less than half of the populated map tiles. The same group later detects position anomalies in high-mobility terminal traces with self-supervised learning, deriving labels from land-use maps in road scenarios~\cite{sanchezmartin2025ojvt}. We share the observation that accurately positioned reports yield better maps, and address the resulting data loss by recovering, within a single day, the reliable reports that an accuracy-based filter discards. Unlike~\cite{qureshi2019binwidth}, we assume no error model, which is unavailable for fused positions; unlike~\cite{sanchezmartin2023tmc,sanchezmartin2025ojvt}, we need neither trace reconstruction nor long sessions, which are rare in immediate \ac{MDT} (Section~\ref{sec:res-data}).

A second line of work embeds location uncertainty into radio-map estimation, which was first proposed for cognitive radio~\cite{romero2022radiomap} and is now also learned from commercial network data, e.g., to predict the radio map of a new antenna tilt~\cite{parera2020tccn}. Kriging also predicts the distribution of its own estimation error, which can set interference constraints for spectrum sharing~\cite{sato2017kriging}. Kriging and Gaussian-process models with uncertain inputs~\cite{braham2016spatial,muppirisetty2016spatial,zhen2022gppu,sato2025nigp} improve predictions when the location-error distribution is known, typically Gaussian and centered on the reported position. Location-free cartography~\cite{teganya2019locfree} avoids positions altogether but yields maps in a feature space rather than on geographic pixels. These approaches complement ours: their uncertainty models need a per-report error distribution, which \ac{MDT} provides only for \ac{GNSS}-located reports, and we show that the error of non-\ac{GNSS} reports is systematic and speed-dependent, which centered error models cannot absorb. Filtering is thus a prerequisite for, not an alternative to, uncertainty-aware interpolation.

A third line re-estimates the position of measurement records from radio features. Ray \emph{et al.}~\cite{ray2016localization} localize \ac{LTE} records without \ac{GNSS} with a median outdoor error of about \SI{20}{m}; Margolies \emph{et al.}~\cite{margolies2017nbl} match measurements to crowdsourced coverage maps; Zhu \emph{et al.}~\cite{zhu2021sequential} exploit sequences of measurement reports; Qi \emph{et al.}~\cite{qi2020ltetrack} track terminals from \ac{LTE} signaling data by keeping the most accurate \ac{TA} values and map matching; \ac{LTE} fingerprinting studies report median errors from about \SI{20}{m} to about \SI{100}{m}~\cite{kanazawa2018field,zhang2019fp,borralho2020,chahoud2025augm}; and industry has proposed geolocation models trained on \ac{GNSS}-tagged \ac{MDT} reports~\cite{zec2025patent}. These methods estimate where a record was produced, less accurately than \ac{GNSS}, so placing measurements on a \SI{20}{m} map with their estimates would inject a new positioning error. We instead decide whether the \emph{reported} position can be trusted, and include a fingerprint-relocalization consistency check from this line of work among our baselines.

\Ac{PU} learning is a mature field~\cite{elkan2008pu,bekker2020pu,kiryo2017nnpu}, including settings where the labeled positives are a biased sample of all positives~\cite{bekker2019sar,kato2019pubias}, as in our case, since \ac{GNSS} availability depends on the environment. Applications in communications and networking are rare, e.g., mobile application traffic classification~\cite{hussey2022pu}. Novelty and outlier detectors such as Isolation Forest~\cite{liu2008iforest} and the local outlier factor~\cite{breunig2000lof} learn from one class only. In mobile crowdsensing, a small set of trusted workers can serve as anchors to assess and select the other contributors~\cite{chen2026tsae}; we similarly use accurately positioned reports as anchors, but assess each report rather than each contributor. Finally, trajectory preprocessing removes physically implausible points from satellite-positioning traces with speed thresholds and smoothing~\cite{lee2011trajectory,zheng2015trajectory,wang2021trajectory}, but applies only to reports within a trace and cannot detect a smooth but consistently wrong trajectory.

To the best of our knowledge, no previous work learns the reliability of \ac{MDT} positions from the reports themselves, with labels that the network produces without human intervention, or validates \ac{MDT}-based maps against an independent same-day measurement campaign (Table~\ref{tab:related}).

\section{MDT Data and the Positioning of Reports}\label{sec:mdt}

This section describes the content of \ac{MDT} reports, how terminals position them, and why position quality is the central obstacle to \ac{MDT}-based coverage maps.

\subsection{Content of an Immediate MDT Report}\label{sec:mdt-content}
In immediate \ac{MDT}, a connected terminal reports measurements periodically or upon radio events; the radio access network timestamps each report with millisecond accuracy and can complement it with base-station measurements.
\begin{itemize}
  \item the \ac{ECGI} of the serving cell, with its \ac{RSRP} and \ac{RSRQ}; the \ac{RSRP} reporting range used in our data spans $-140$ to $-44$\,dBm in \SI{1}{dB} steps~\cite{3gpp36133};
  \item the identities and \ac{RSRP} of the neighbor cells detected by the terminal, up to eight, ranked by received power;
  \item when available, the terminal location as latitude and longitude. A location computed by the \ac{GNSS} receiver comes with an uncertainty ellipse, i.e., the semi-major and semi-minor axes and the orientation of the region containing the true position with a given confidence. Altitude and horizontal speed may also be included, even without an ellipse.
\end{itemize}
The network also associates with each report the terminal \ac{PHR} and a distance derived from its \ac{TA}. The \ac{TA} compensates the terminal-to-base-station propagation delay and is measured with a resolution of 2 basic time units for distances up to about \SI{20}{km}~\cite{3gpp36133}, i.e., about \SI{10}{m} of terminal-to-site distance. The \ac{PHR}, the margin between maximum and current uplink transmit power, is related to the uplink path loss.
This work uses the serving and neighbor cell identities and \ac{RSRP}, the \ac{TA}, the \ac{PHR} and the location information, all available in the operator datasets (Section~\ref{sec:setup}).

\subsection{How Terminals Determine Their Position}\label{sec:mdt-gnss}
\begin{figure}[!t]
\centering
\begin{tikzpicture}[x=0.66mm,y=5.6mm,font=\scriptsize]
% lanes
\foreach \y/\t in {3/GNSS receiver,2/Position source,1/RSRP measured,0/MDT reports}
  \node[anchor=east,align=right] at (-2,\y) {\t};
\draw[->,thick,gray] (0,-0.8) -- (100,-0.8) node[below left] {time};
% GNSS receiver on/off
\draw[line width=3pt,blue!70!black] (8,3) -- (20,3);
\draw[line width=3pt,blue!70!black] (70,3) -- (80,3);
\draw[gray] (0,3) -- (8,3) (20,3) -- (70,3) (80,3) -- (98,3);
\node[blue!70!black] at (14,3.45) {on};
\node[gray] at (45,3.45) {off};
% position source segments
\fill[blue!60] (8,1.8) rectangle (20,2.2); \node at (14,2) {\color{white}GNSS};
\fill[orange!60] (20,1.8) rectangle (40,2.2); \node at (30,2) {inertial};
\fill[orange!35] (40,1.8) rectangle (70,2.2); \node at (55,2) {cached / network};
\fill[blue!60] (70,1.8) rectangle (80,2.2); \node at (75,2) {\color{white}GNSS};
\fill[orange!60] (80,1.8) rectangle (98,2.2); \node at (89,2) {inertial};
\fill[orange!35] (0,1.8) rectangle (8,2.2);
% RSRP continuous
\foreach \x in {1,3,...,97} \draw (\x,0.8) -- (\x,1.2);
% reports
\foreach \x/\c in {5/orange,17/blue,27/orange,49/orange,63/orange,77/blue,91/orange}
  {\draw[->,thick,\c!80!black] (\x,0.7) -- (\x,0.12); \fill[\c!80!black] (\x,0) circle (1.6pt);}
\node[blue!80!black] at (17,-0.42) {with ellipse};
\node[orange!80!black] at (49,-0.42) {no ellipse};
% misalignment
\draw[<->,red!70!black] (40,1.5) -- (49,1.5) node[right=-1pt] {$\Delta t$};
\end{tikzpicture}
\caption{Positioning of reports (schematic). RSRP is measured continuously; each report carries the latest position, with an ellipse only if from GNSS; $\Delta t$ is the position age.}\label{fig:positioning}
\end{figure}
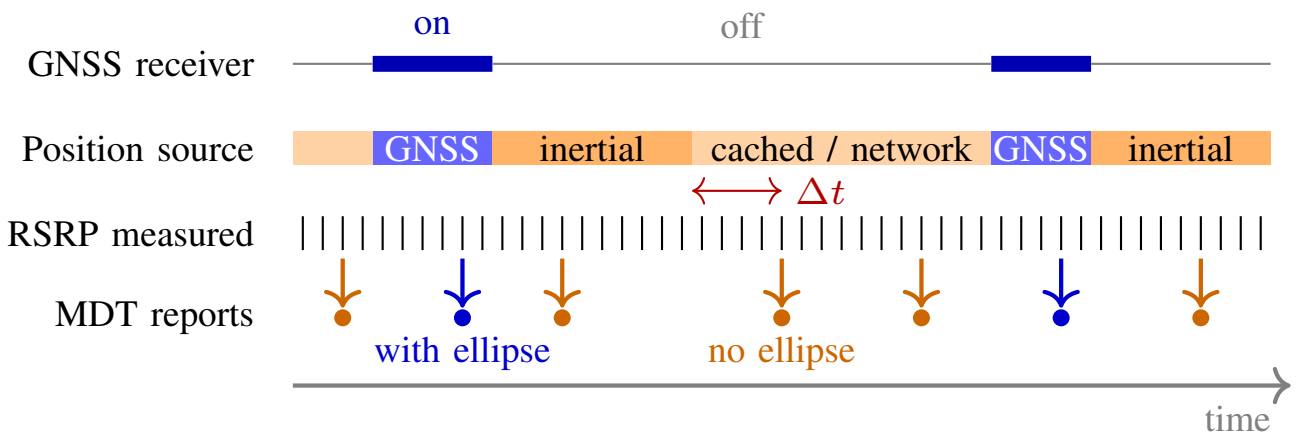

The location field is the only part of the report produced by a process that the operator neither controls nor observes. Smartphones keep their power-hungry \ac{GNSS} receiver off most of the time and activate it when an application requests an accurate location, or according to vendor-specific power-saving policies~\cite{kjaergaard2012power}. Otherwise, the operating system answers location requests with fused estimates: the last \ac{GNSS} position propagated with inertial sensors, a cached position, or network-based positioning from Wi-Fi access points and cells, whose error ranges from tens of meters with Wi-Fi to more than one kilometer without~\cite{nedelkov2020nlp,chun2025nlp}. Such estimates reach \ac{MDT} reports without an uncertainty ellipse, although the \ac{RSRP} is measured continuously (Fig.~\ref{fig:positioning}). The accuracy of the reported position is thus known only for reports positioned by the \ac{GNSS} receiver, which we call \emph{\ac{GNSS}-located}. For all other reports, the position may be accurate, slightly displaced, or entirely wrong, and nothing in the report reveals which.

Even an accurate position may not match where the \ac{RSRP} was measured. Positioning and radio measurements are independent processes in the terminal, which reports the most recent position available~\cite{3gpp37320}, possibly computed seconds before the \ac{RSRP} sample. This time misalignment ($\Delta t$ in Fig.~\ref{fig:positioning}) matters for moving terminals: at \SI{50}{km/h}, \SI{3}{s} correspond to about \SI{40}{m}, i.e., two pixels of a \SI{20}{m} map.

\subsection{Implications for Coverage Maps}\label{sec:mdt-implications}
A coverage map aggregates the \ac{RSRP} of the reports falling in each pixel, which entails two requirements. First, each pixel needs enough samples. A terminal \ac{RSRP} measurement must be accurate within $\pm\SI{4.5}{dB}$ under normal conditions and $\pm\SI{8}{dB}$ at high received power~\cite{3gpp36133}, and hand grip, body losses and terminal placement add random attenuation. Assuming independent errors with overall standard deviation $\sigma=\SI{6}{dB}$, estimating the mean level of a pixel with a standard error of \SI{1}{dB} requires about $(\sigma/\SI{1}{dB})^2=36$ samples, and about 57 with the median. Second, samples must be attributed to the right pixel. A misplaced report contributes the \ac{RSRP} of its true location, so the error depends on where it actually comes from: indoor reports attributed to a nearby street pixel lower the estimate, because of building penetration losses, whereas reports collected close to a site and attributed to a farther pixel raise it. Restricting the map to \ac{GNSS}-located reports with a small ellipse satisfies the second requirement but not the first; using all reports, the first but not the second. The magnitude and sign of the resulting distortion cannot be predicted a priori; Section~\ref{sec:results} measures them against an independent reference.

\section{Problem Formulation}\label{sec:problem}

We formalize coverage mapping from a selected subset of \ac{MDT} reports, relate its error to the reliability of the reported positions, and state the selection of reliable reports as a learning problem.

\begin{figure*}[t]
\centering
% Processing chain of the proposed method (four stages).
\definecolor{cgnss}{HTML}{1D4E89}\definecolor{cprop}{HTML}{E07A1F}\definecolor{cgray}{HTML}{8C8C8C}
\begin{tikzpicture}[x=1mm, y=1mm, font=\scriptsize,
  stage/.style={draw=black!35, rounded corners=3pt, fill=black!2, minimum width=41mm, minimum height=44mm},
  ttl/.style={font=\footnotesize\bfseries, anchor=north west},
  gp/.style={circle, fill=cgnss, inner sep=0pt, minimum size=1.5mm},
  gu/.style={circle, draw=cgray, fill=white, inner sep=0pt, minimum size=1.5mm},
  gk/.style={circle, fill=cprop, inner sep=0pt, minimum size=1.5mm},
  note/.style={font=\tiny, text=black!65, align=left, anchor=south west},
  arr/.style={-{Latex[length=2.2mm]}, very thick, black!55},
  tarr/.style={-{Latex[length=1.3mm]}, black!70}]
% stage boxes (each spans y in [-22, 22])
\foreach \i/\t in {0/{1. Reports and labels}, 1/{2. Geo-radio consistency}, 2/{3. PU scoring}, 3/{4. Selection and map}} {
  \node[stage] (s\i) at (\i*45+20.5, 0) {};
  \node[ttl] at ($(s\i.north west)+(1.5,-1.2)$) {\t};
}
\foreach \i/\j in {0/1, 1/2, 2/3} \draw[arr] (s\i.east) -- (s\j.west);
% ---- 1. reports on the map grid, split by the GNSS ellipse
\begin{scope}[shift={(2.5,-3)}]
  \draw[black!20, step=6] (0,0) grid (36,18);
  \foreach \p in {(3,4),(8,14),(14,16),(20,9),(27,15),(32,5),(10,7),(25,3)} \node[gp] at \p {};
  \foreach \p in {(5,10),(12,2.5),(16,12),(22,14),(24,7),(29,11),(31,16.5),(34,13),(2,15),(15,6),(33,9),(19,3),(11,12.5),(7,1.5)} \node[gu] at \p {};
\end{scope}
\node[gp] (l1) at (4,-9) {}; \node[anchor=west] at (5.5,-9) {$\mathcal{P}$: \ac{GNSS} ellipse $a_r\le\tau$};
\node[gu] (l2) at (4,-13.5) {}; \node[anchor=west] at (5.5,-13.5) {$\mathcal{U}$: all other reports};
\node[note] at (1.5,-21) {$a_r$ is used only for the labels};
% ---- 2. one report checked against the positives of its 50 m pixel
\begin{scope}[shift={(48,0)}]
  \draw[black!45, fill=cgnss!6] (0,0) rectangle (14,14);
  \foreach \p in {(3,3),(4,10),(8,12),(11,7),(11.5,2.5),(6.5,6)} \node[gp] at \p {};
  \node[circle, fill=cprop, inner sep=0pt, minimum size=2.1mm] (r) at (9,9.5) {};
  \node[text=cprop, font=\scriptsize] at (10.6,11.3) {$r$};
  \node[anchor=north west, align=left, font=\tiny, text=black!70] at (15.5,14) {geo-radio pixel\\ $\ell(\mathbf{p}_r)$ of side \SI{50}{m}\\[2pt] \textcolor{cgnss}{$\bullet$} positives of the\\ \hspace{2mm}other folds\\[2pt] \textcolor{cprop}{$\bullet$} report to score};
  \node[anchor=north west, align=left] at (-1,-2) {$\phi_1$: share of $\mathcal{P}_\ell$ served by $c_r$\\[1pt] $\phi_2$: $|d_r-{}$median \acs{TA} of $\mathcal{P}_{\ell,c_r}|$\\[1pt] $\phi_3$: neighbors $\mathcal{N}_r$ vs.\ those of $\mathcal{P}_\ell$};
\end{scope}
\node[note] at (46.5,-21) {no \acs{GNSS} field enters the features};
% ---- 3. classifier P vs U over spatial folds, score distribution of U
\begin{scope}[shift={(92.5,0)}]
  \node[anchor=west] (z) at (0,12) {$\mathbf{z}_r=[\mathcal{F}_{\mathrm{FP}}(r),\phi_1,\phi_2,\phi_3]$};
  \node[draw=black!50, fill=white, rounded corners=1.5pt, align=center, minimum width=34mm] (clf) at (18,3.5)
     {gradient-boosting classifier: $\mathcal{P}$ vs.\ $\mathcal{U}$\\ out of spatial fold (\SI{1}{km} blocks)};
  \draw[tarr] (18,9.8) -- (clf.north);
  \draw[tarr] (clf.south) -- (18,-4.2) node[midway, right] {$g_r$};
  \foreach \x/\h in {0/1.5,3/3,6/5,9/7.5,12/9,15/8.5,18/7,21/5.5,24/4,27/3,30/2,33/1.2} {
    \ifnum\x<24 \fill[cgray!55] (\x+0.5,-18) rectangle ++(2.5,\h); \else \fill[cprop!85] (\x+0.5,-18) rectangle ++(2.5,\h); \fi }
  \draw[black!60] (0,-18) -- (36.5,-18);
  \draw[dashed] (24.25,-19) -- (24.25,-8) node[above, font=\scriptsize, inner sep=1pt] {$\theta_q$};
  \node[font=\tiny, text=cprop, align=center] at (31,-8.5) {top $q$};
\end{scope}
\node[note] at (91.5,-21.6) {scores of $\mathcal{U}$};
% ---- 4. selected reports and map
\begin{scope}[shift={(137.5,-3)}]
  \foreach \x/\y/\c in {0/12/30,6/12/50,12/12/65,18/12/60,24/12/40,30/12/25,
                        0/6/45,6/6/70,12/6/85,18/6/80,24/6/55,30/6/35,
                        0/0/25,6/0/40,12/0/60,18/0/65,24/0/45,30/0/25}
    \fill[cgnss!\c!white] (\x,\y) rectangle ++(6,6);
  \draw[white, step=6] (0,0) grid (36,18);
  \foreach \p in {(3,4),(8,14),(14,16),(20,9),(27,15),(32,5),(10,7),(25,3)} \node[gp, draw=white, line width=0.3pt] at \p {};
  \foreach \p in {(16,12),(22,14),(29,11),(11,12.5),(15,6)} \node[gk, draw=white, line width=0.3pt] at \p {};
\end{scope}
\node[anchor=west] at (137,-9) {$\mathcal{S}_q=\mathcal{P}\cup\{r\in\mathcal{U}: g_r\ge\theta_q\}$};
\node[anchor=west] at (137,-13.5) {$\hat\mu_{k,c}$: median \acs{RSRP} per map entry};
\node[note] at (136.5,-21) {rejected reports are discarded};
\end{tikzpicture}
\caption{Proposed processing chain. (1)~The \ac{GNSS} ellipse defines the labels. (2)~Each report is compared with the positives of its geo-radio pixel, computed on other folds. (3)~A classifier separates positives from unlabeled reports, out of spatial fold. (4)~Positives and top-$q$ unlabeled reports form the map.}\label{fig:pipeline}
\end{figure*}
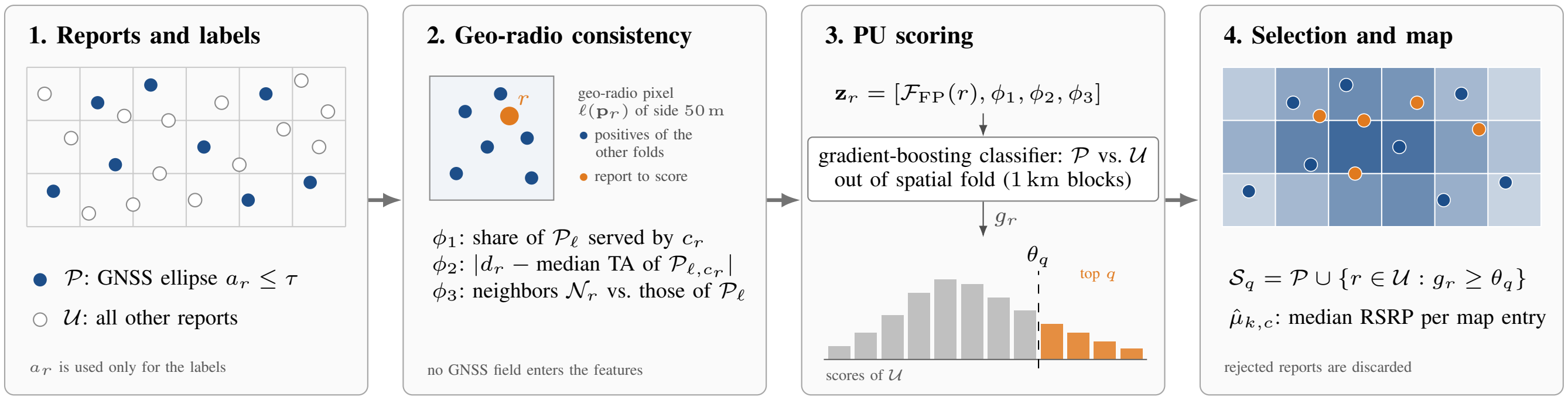

\subsection{Coverage Map and Reliable Reports}
The area of interest is partitioned into square pixels of side $L$, and $k(\mathbf{p})$ denotes the pixel containing position $\mathbf{p}$. A coverage map assigns to each pixel-cell pair $(k,c)$, called a \emph{map entry}, the typical \ac{RSRP} $\mu_{k,c}$ of cell $c$ in pixel $k$ as measured by terminals. Let $\mathcal{R}$ be the set of reports collected in the area during an observation window. Report $r\in\mathcal{R}$ carries a reported position $\mathbf{p}_r$, radio features $\mathbf{x}_r$ (serving cell $c_r$, neighbor cells and their \ac{RSRP}, \ac{TA}-based distance $d_r$ from the serving site, \ac{PHR}), and the serving-cell \ac{RSRP}
\begin{equation}\label{eq:report}
\rho_r=\mu_{k^\star_r,c_r}+\varepsilon_r,
\end{equation}
where $k^\star_r$ is the pixel where the terminal actually measured and $\varepsilon_r$ is a random term with standard deviation $\sigma$ collecting measurement tolerance and terminal-dependent losses. Report $r$ is \emph{reliable}, $y_r=1$, if it falls in the right pixel, i.e., $k(\mathbf{p}_r)=k^\star_r$; otherwise $y_r=0$. With $L=\SI{20}{m}$, a pedestrian report positioned \SI{5}{m} from the true position is reliable in most cases, whereas one measured inside a building \SI{60}{m} from its reported street pixel is not, and adds an indoor measurement to an outdoor pixel.

\subsection{Error of a Map Built from Selected Reports}
Given selected reports $\mathcal{S}\subseteq\mathcal{R}$, map entry $(k,c)$ is estimated as the median \ac{RSRP} of those located in $k$ and served by $c$:
\begin{equation}\label{eq:map}
\hat\mu_{k,c}(\mathcal{S})=\operatorname{median}\{\rho_r: r\in\mathcal{S},\,k(\mathbf{p}_r)=k,\,c_r=c\}.
\end{equation}
The estimate requires at least $n_{\min}$ reports. Let $n_{k,c}$ be the number of selected reports contributing to $\hat\mu_{k,c}$ and $\lambda_{k,c}$ the fraction of unreliable ones. By~\eqref{eq:report}, reliable reports are distributed around $\mu_{k,c}$; unreliable ones carry the level of other locations and are distributed around $\mu_{k,c}+\delta_{k,c}$, where the \emph{contamination offset} $\delta_{k,c}$ is the average difference between the true level where they were measured and $\mu_{k,c}$. For simplicity, consider the sample mean: its expected value is $\mu_{k,c}+\lambda_{k,c}\delta_{k,c}$ and its variance approximately $\sigma^2/n_{k,c}$, so its mean squared error is 
\begin{equation}\label{eq:mse}
E\big[(\hat\mu_{k,c}-\mu_{k,c})^2\big]\approx\big(\lambda_{k,c}\,\delta_{k,c}\big)^2+\frac{\sigma^2}{n_{k,c}}.
\end{equation}
The median, used for its robustness to outliers, behaves similarly, with a variance about $\pi/2$ times larger for Gaussian errors. The first term in~\eqref{eq:mse} is the squared bias due to unreliable reports, which does not vanish as $n_{k,c}$ grows because $\delta_{k,c}$ is systematic; the second is the sampling error, which decreases as more reports are selected. Selecting only reliable reports cancels the first term but leaves $n_{k,c}$ small or entries without an estimate; selecting all reports maximizes $n_{k,c}$ but admits contamination. A good selection adds likely reliable reports as long as the reduction of the sampling error outweighs the added contamination.

\subsection{Positive-Unlabeled Setting}
The reliability $y_r$ is never observed; what is observed is whether the position comes from the \ac{GNSS} receiver with a small uncertainty. Let $a_r$ be the semi-major axis of the uncertainty ellipse of report $r$, with $a_r=\infty$ if absent, and define the label
\begin{equation}\label{eq:label}
s_r=\begin{cases}1 & \text{if } a_r\le\tau,\\ 0 & \text{otherwise,}\end{cases}
\end{equation}
with $\tau=\SI{5}{m}$ unless stated otherwise. If $s_r=1$, the position is accurate and, apart from the time misalignment of Section~\ref{sec:mdt-gnss}, the report is reliable; these \emph{\ac{GNSS}-accurate} reports form the labeled positives $\mathcal{P}=\{r:s_r=1\}$. If $s_r=0$, nothing can be concluded: $\mathcal{U}=\mathcal{R}\setminus\mathcal{P}$ mixes reliable reports, e.g., of static terminals or positioned shortly after a \ac{GNSS} measurement, with unreliable ones in unknown proportion. Since no unreliable example is known, the task is a \ac{PU} learning problem~\cite{elkan2008pu,bekker2020pu}.

The goal is a score $g_r$ ranking the reports of $\mathcal{U}$ by their probability of being reliable, computed only from the radio features and the reported position, available for every report, and hence without any \ac{GNSS}-derived field. Adding the top-ranked reports to $\mathcal{P}$ should reduce the error~\eqref{eq:mse} and increase the number of estimable map entries. Since $y_r$, $\lambda_{k,c}$ and $\delta_{k,c}$ cannot be measured from \ac{MDT} data alone, the selection is evaluated through the map error against an independent reference, not through classification metrics on the labels $s_r$.
\section{Reliability-Aware Filtering of MDT Reports}\label{sec:method}

The proposed method scores each \ac{MDT} report by how likely its reported position is to be reliable, and builds the coverage map from the \ac{GNSS}-accurate reports and the highest-scoring unlabeled ones. Its key idea is that \ac{GNSS}-accurate reports describe, pixel by pixel, what a correctly positioned report observes: which cells serve it, at which \ac{TA} distance, and which neighbor cells it detects. A report whose observations agree with those expected at its reported position is likely correctly positioned; one that disagrees is likely misplaced, however plausible its radio measurements are in isolation.
Fig.~\ref{fig:pipeline} summarizes the processing chain. Sections~\ref{sec:features} and~\ref{sec:pu} define the features and the \ac{PU} scoring, Section~\ref{sec:selection} turns scores into a coverage map, Section~\ref{sec:modelsel} selects the free parameters, and Section~\ref{sec:complexity} discusses complexity and deployment.

\subsection{Inputs and Features}\label{sec:features}
The input is the set $\mathcal{R}$ of reports collected in an area during one day, each with reported position $\mathbf{p}_r$ (projected onto a metric grid), radio features $\mathbf{x}_r$, serving-cell \ac{RSRP} $\rho_r$ and, if present, the semi-major axis $a_r$ of its \ac{GNSS} ellipse. The ellipse only defines the labels~\eqref{eq:label}, which split $\mathcal{R}$ into $\mathcal{P}$ and $\mathcal{U}$; it is never a feature, so that every report can be scored. Each report is described by two groups of features.

\emph{Radio fingerprint} ($\mathcal{F}_{\mathrm{FP}}$) describes what the terminal observes, regardless of its position: the identities of the serving cell, of its \ac{eNB} and of the first three neighbor cells, the number of neighbor cells, the \ac{TA} distance $d_r$, the \ac{PHR}, and the serving-cell \ac{RSRP} with its differences from the \ac{RSRP} of the first three neighbors. The ablation variant $\mathcal{F}_{\mathrm{FP}\setminus\mathrm{RSRP}}$ removes all \ac{RSRP} values, so that the selection cannot depend on the mapped quantity.

\emph{Geo-radio consistency} ($\mathcal{F}_{\mathrm{GEO}}$) compares the observations of a report with those of the \ac{GNSS}-accurate reports in the pixel of its reported position. These geo-radio pixels have a side of \SI{50}{m}, larger than the map pixels, to collect enough positives. Let $\ell=\ell(\mathbf{p}_r)$ be the geo-radio pixel of $\mathbf{p}_r$, $\mathcal{P}_{\ell}$ the \ac{GNSS}-accurate reports in $\ell$, $\mathcal{P}_{\ell,c}\subseteq\mathcal{P}_\ell$ those served by cell $c$, and $\mathcal{N}_{r'}$ the neighbor cells of report $r'$. We define
\begin{align}
\phi_1(r)&=\log\frac{|\mathcal{P}_{\ell,c_r}|+\tfrac12}{|\mathcal{P}_{\ell}|+1}, \label{eq:phi1}\\
\phi_2(r)&=\big|d_r-\operatorname{median}\{d_{r'}:r'\in\mathcal{P}_{\ell,c_r}\}\big|, \label{eq:phi2}\\
\phi_3(r)&=J\Big(\mathcal{N}_r,\textstyle\bigcup_{r'\in\mathcal{P}_{\ell}}\mathcal{N}_{r'}\Big), \label{eq:phi3}
\end{align}
where $J(A,B)=|A\cap B|/|A\cup B|$ is the Jaccard index, and $\mathcal{F}_{\mathrm{GEO}}=\{\phi_1,\phi_2,\phi_3\}$. The feature vector $\mathbf{z}_r=[\mathcal{F}_{\mathrm{FP}}(r),\phi_1(r),\phi_2(r),\phi_3(r)]$ thus depends on both the radio features and the reported position. Each geo-radio feature tests the reported position:
\begin{itemize}
  \item $\phi_1$, the smoothed log-fraction of positives in the pixel served by the cell of $r$, is low when this cell is rarely observed there;
  \item $\phi_2$, the deviation of $d_r$ from the typical \ac{TA} distance of the same cell in the pixel, is large when the distance from the serving site is incompatible with the reported position;
  \item $\phi_3$, the overlap between the neighbor cells of $r$ and those of the positives in the pixel, is low when $r$ sees a different radio neighborhood.
\end{itemize}
In a pixel without positives, $\phi_1$ takes its smoothed value $\log\tfrac12$, while $\phi_2$ and $\phi_3$ are treated as missing values by the classifier.

To prevent each positive from trivially agreeing with itself, the reports are randomly assigned to five folds, and the statistics for one fold are computed from the positives of the other four. Assigning whole sessions to the same fold gives practically the same scores and maps (Section~\ref{sec:res-robust}). The count $|\mathcal{P}_\ell|$ is not a feature, except in the ablation study: it is high where \ac{GNSS} works well, typically outdoors, and would teach the model where \ac{GNSS} is available rather than whether a position is correct. It still enters indirectly, since $\phi_1$ decreases with $|\mathcal{P}_\ell|$ when the serving cell is absent from the pixel and the neighbor set in $\phi_3$ grows with it; Section~\ref{sec:res-robust} checks that this causes no preference for outdoor positions.

\subsection{PU Scoring}\label{sec:pu}
Following Elkan and Noto~\cite{elkan2008pu}, a probabilistic classifier $g$ is trained to separate $\mathcal{P}$ from $\mathcal{U}$, i.e., to estimate $g(\mathbf{z})\approx P(s{=}1\mid\mathbf{z})$. Under the \ac{SCAR} assumption, labeled positives are a random sample of all reliable reports, and
\begin{equation}\label{eq:elkan}
P(y{=}1\mid\mathbf{z})=\frac{g(\mathbf{z})}{\kappa},\qquad \kappa=E\big[g(\mathbf{z})\mid s{=}1\big].
\end{equation}
The probability of being reliable is thus proportional to $g$, so ranking the reports by $g$ is equivalent to ranking them by their probability of being reliable. Class-balanced training, used below, transforms the optimal $g$ monotonically and leaves this ranking unchanged. Since the probability of an accurate \ac{GNSS} position depends on the environment, \ac{SCAR} does not strictly hold~\cite{bekker2019sar}; we therefore use $g_r=g(\mathbf{z}_r)$ only as a ranking score, never as a calibrated probability, and assess the ranking through the resulting maps.
The classifier is a \ac{HGB} ensemble of decision trees~\cite{ke2017lightgbm} with class-balanced weights, which handles missing values natively, captures non-linear feature interactions, and scales to millions of reports. Since a model that has seen a report or its immediate neighborhood would score it optimistically, the area is divided into \SI{1}{km}$\times$\SI{1}{km} blocks assigned to five spatial folds, and each report is scored by a model trained on the other folds (Algorithm~\ref{alg:pu}; hyper-parameters in Appendix~\ref{app:impl}).

\begin{algorithm}[!t]
\caption{PU scoring of MDT reports}\label{alg:pu}
\begin{algorithmic}[1]
\Require reports $\mathcal{R}$ with $(\mathbf{p}_r,\mathbf{x}_r,a_r)$; threshold $\tau$
\Ensure score $g_r$ for every $r\in\mathcal{R}$
\State $s_r\gets 1$ if $a_r\le\tau$, else $0$ \Comment{labels, Eq.~\eqref{eq:label}}
\State assign each report to a random fold $f_r\in\{1,\dots,5\}$
\For{each fold $f$}
  \State statistics of $\{r: s_r{=}1, f_r{\neq}f\}$ per pixel
  \State compute $\phi_1,\phi_2,\phi_3$ for $\{r:f_r=f\}$ \Comment{Eqs.~\eqref{eq:phi1}--\eqref{eq:phi3}}
\EndFor
\State build $\mathbf{z}_r$ for all $r$
\State assign each \SI{1}{km} block to a spatial fold $b\in\{1,\dots,5\}$
\For{each spatial fold $b$}
  \State train classifier $\hat g_b$ on $\{(\mathbf{z}_r,s_r): r\notin b\}$
  \State $g_r\gets\hat g_b(\mathbf{z}_r)$ for all $r\in b$
\EndFor
\State \Return $\{g_r\}$
\end{algorithmic}
\end{algorithm}

\subsection{From Scores to Coverage Maps}\label{sec:selection}
The map is built from the positives and the best-ranked unlabeled reports. Let $\theta_q$ be the $(1-q)$-quantile of the scores of the reports in $\mathcal{U}$, so that a fraction $q$ of them has a score above $\theta_q$. The \emph{hard} filter selects
\begin{equation}\label{eq:hard}
\mathcal{S}_q=\mathcal{P}\cup\{r\in\mathcal{U}: g_r\ge\theta_q\},
\end{equation}
and the map is~\eqref{eq:map} with $\mathcal{S}=\mathcal{S}_q$. The retained fraction $q$, the only operating parameter, balances the two terms of~\eqref{eq:mse}: a small $q$ adds few, very likely reliable reports, a large $q$ adds many but increasingly unreliable ones. As a fraction rather than a threshold on $g$, it is comparable across days and areas with different score distributions.
The \emph{soft} filter keeps all reports with weights $w_r=1$ for positives and $w_r=1/\big(1+\exp(-(g_r-\theta_q)/T)\big)$ for unlabeled reports, which decrease smoothly below $\theta_q$ at a rate set by the temperature $T$. The map entry is the weighted median \ac{RSRP}, defined where the weights sum to at least $n_{\min}$.

\subsection{Choice of the Parameters}\label{sec:modelsel}
Only the feature set, $q$ and $T$ are chosen from data, by minimizing the map \ac{RMSE} against the scanner reference on one day (Section~\ref{sec:res-robust} gives a reference-free criterion for $q$). They are then kept fixed on a different day, on which all results are reported, so that no parameter is tuned on the evaluation data. On that day, scores come from within-day models or, to test transfer across days, from the model trained on the selection day.

\subsection{Complexity and Deployment}\label{sec:complexity}
The per-pixel statistics need one pass over the data, and scoring a report needs three table lookups and the tree ensemble, without session reconstruction or map matching. On a 32-core server, training on $2\cdot10^6$ reports takes \SI{7.8}{s}, the model occupies \SI{0.68}{MB}, scoring takes \SI{0.57}{\micro s} per report, and the features of the \num{10.2e6} reports of one day take \SI{4.6}{s}. A city-day of reports is thus filtered in about \SI{10}{s} with a model trained beforehand, e.g., on a previous day, and in about \SI{18}{s} including training, against about \SI{90}{s} for the fingerprint-relocalization baseline (Section~\ref{sec:baselines}). The filter can therefore run in the \ac{MDT} collection chain and discard unreliable reports before storage.

\section{Experimental Setup}\label{sec:setup}

% This section describes the \ac{MDT} datasets, the scanner reference, the metrics used to compare coverage maps and the baselines. Parameters are selected on 2 October and evaluated on 4 June, the day of the scanner session.

\subsection{MDT Datasets}\label{sec:data-mdt}
We use two days of \ac{LTE} immediate \ac{MDT} reports with the fields of Section~\ref{sec:mdt-content}, collected by a national operator in the Bologna area, Italy, on 4 June and 2 October 2025 (Table~\ref{tab:data}), within the urban area covered by the scanner plus a margin of about \SI{2}{km}, i.e., about \SI{12}{km}$\times$\SI{8}{km}. The datasets are covered by a non-disclosure agreement with the operator and cannot be shared; Appendix~\ref{app:impl} details implementation and data processing.
%The data are covered by a non-disclosure agreement with the operator and cannot be shared. The code and a generator of synthetic data are released as open source (Appendix~\ref{app:impl}).

\subsection{Scanner Reference}\label{sec:data-scanner}
The reference was collected with a Rohde \& Schwarz TSMA6 network scanner, which decodes every detectable \ac{LTE} cell and logs its \ac{ECGI}, \ac{RSRP} and \ac{RSRQ} with the position of its own \ac{GNSS} receiver at measurement time. With the antenna at a controlled position, the scanner was carried on foot and on board cars, buses and trains along routes covering the study area during June 2025, including a car session in Bologna on 4 June, the day of the first \ac{MDT} dataset. Of the cells detected by the scanner, \SI{80}{\percent} also appear as serving cells in the \ac{MDT} data.

\begin{table}[t]
\centering
\caption{Datasets.}\label{tab:data}
\begin{tabular}{@{}lrr@{}}
\toprule
\ac{MDT} dataset & 4 June 2025 & 2 Oct. 2025 \\
\midrule
Reports in the study area & \num{10155622} & \num{8298150} \\
\ac{GNSS}-located reports & \SI{13.6}{\percent} & \SI{8.2}{\percent} \\
\ac{GNSS}-accurate reports ($\mathcal{P}$) & \SI{5.3}{\percent} & \SI{3.6}{\percent} \\
Serving cells & \num{1454} & \num{1440} \\
\midrule
Scanner reference & \multicolumn{2}{r}{June 2025} \\
\midrule
Operator \ac{LTE} samples & \multicolumn{2}{r}{\num{190634}} \\
Operator cells & \multicolumn{2}{r}{\num{775}} \\
Map entries ($L=\SI{20}{m}$) & \multicolumn{2}{r}{\num{45698}} \\
\bottomrule
\end{tabular}
\end{table}

\begin{figure*}[t]
\centering
\includegraphics[width=0.85\textwidth]{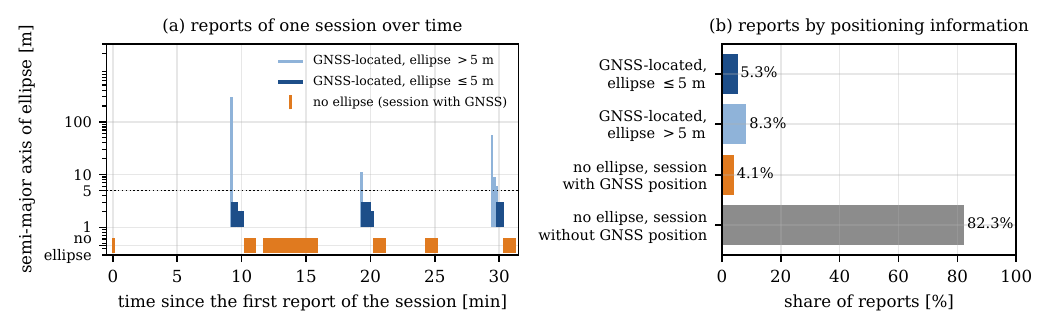}
\caption{Positioning information in the MDT reports of 4 June 2025. (a) First half hour of one session: bars give the GNSS ellipse semi-major axis (log scale, dotted line at \SI{5}{m}); bottom-row marks are reports without ellipse. (b) Share of reports by type of positioning information.}\label{fig:sessions}
\end{figure*}

\subsection{Evaluation Metrics}\label{sec:metrics}
Scanner and terminals differ in antenna gain and placement, body and vehicle losses, and \ac{RSRP} measurement on cells with multiple transmit antennas, so their absolute offset is unknown and its estimation is outside our scope. We therefore compare maps \emph{relative to each other} against the same reference map $\mu^{\mathrm{ref}}$, whose entry $\mu^{\mathrm{ref}}_{k,c}$ is the median scanner \ac{RSRP} of cell $c$ in pixel $k$. The level is anchored to the \ac{GNSS}-only map $\hat\mu^{\mathcal{P}}=\hat\mu(\mathcal{P})$, i.e., the map~\eqref{eq:map} built from \ac{GNSS}-accurate reports only, whose level, unlike that of the other reports, does not depend on the terminal speed (Section~\ref{sec:res-anatomy}). For a map $\hat\mu$, let $\mathcal{K}(\hat\mu)$ be the set of map entries where both $\hat\mu$ and $\mu^{\mathrm{ref}}$ are defined, with $n_{\min}=3$ for $\hat\mu$. For each entry we define the error
\begin{equation}\label{eq:err}
e_{k,c}=\hat\mu_{k,c}-\mu^{\mathrm{ref}}_{k,c}-\beta,
\end{equation}
where $\beta$ is the mean difference between the \ac{GNSS}-only map and the reference over their common entries:
\begin{equation}\label{eq:offset}
\beta=\frac{1}{|\mathcal{K}(\hat\mu^{\mathcal{P}})|}\sum_{(k,c)\in\mathcal{K}(\hat\mu^{\mathcal{P}})}\big(\hat\mu^{\mathcal{P}}_{k,c}-\mu^{\mathrm{ref}}_{k,c}\big).
\end{equation}
% The same offset $\beta$ is removed from all maps. Hence the \ac{GNSS}-only map has zero mean error by construction, 
The same $\beta$ is removed from all maps of a day. The reference map $\mu^{\mathrm{ref}}$ is built once from the whole campaign and used both on 2 October, to select the parameters (Section~\ref{sec:modelsel}), and on 4 June, to evaluate the maps, whereas $\beta$ is estimated on each day from its \ac{GNSS}-only map. Hence the \ac{GNSS}-only map has zero mean error by construction, and the other maps are measured relative to its level. For each map we report:
\begin{itemize}
  \item the number $|\mathcal{K}(\hat\mu)|$ of evaluable map entries, which measures the covered area;
  \item the \emph{level difference} $\bar e$, i.e., the mean of $e_{k,c}$ over $\mathcal{K}(\hat\mu)$, positive ($\bar e>0$) when the map overestimates and negative ($\bar e<0$) when it underestimates coverage relative to the \ac{GNSS}-accurate reports;
  \item the \ac{RMSE}, $\sqrt{\overline{e^2}}$, and the 90th percentile of $|e_{k,c}|$, which reflect both the level difference and the error spread;
  \item two offset-free metrics: the standard deviation of $e_{k,c}$ and the Pearson correlation between $\hat\mu$ and $\mu^{\mathrm{ref}}$.
\end{itemize}
Since nearby pixels share propagation conditions and reports, their errors are correlated, and resampling individual entries would underestimate the uncertainty. We therefore compute \SI{95}{\percent}~\acp{CI} with a spatial block bootstrap~\cite{lahiri2003resampling}, resampling \SI{500}{m}$\times$\SI{500}{m} blocks of map entries with replacement \num{1000} times. Two maps are compared on their common entries with the same bootstrap on the difference of their \acp{RMSE}, and with a Wilcoxon signed-rank test~\cite{wilcoxon1945} on the per-block differences of their mean squared errors, which also respects the spatial correlation.

\subsection{Baselines}\label{sec:baselines}
Rule-based filters have no free parameter; every other method scores each report, and its fraction $q$ is selected on 2 October as for the proposed method, except the geo-radio-only and \ac{GNSS}-availability-proxy ablations, which use the $q$ of the proposed method. We compare:
\begin{itemize}
  \item all geolocated reports, unfiltered;
  \item \ac{GNSS}-only filtering, i.e., accuracy thresholding inspired by~\cite{sanchezmartin2023tmc}, with $\tau=\SI{5}{m}$ and relaxed thresholds $\tau=10$, 20 and \SI{50}{m};
  \item the trace-based filter of~\cite{sanchezmartin2023tmc}, which keeps reports with an ellipse below \SI{20}{m} and those without ellipse logged up to one minute after such a position in the same session;
  \item \ac{FRC}, derived from fingerprint-based geolocation of network measurements~\cite{ray2016localization,kanazawa2018field}, which learns from the \ac{GNSS}-accurate reports to predict the position from the radio fingerprint and ranks each report by the distance between its reported and predicted positions;
  \item one-class novelty detection, i.e., an Isolation Forest~\cite{liu2008iforest} trained on the positives only with the proposed features, to measure the benefit of also learning from unlabeled reports;
  \item kinematic plausibility, a trajectory-consistency criterion for cleaning satellite-positioning traces~\cite{lee2011trajectory,zheng2015trajectory}, which ranks each report by the speed implied by its displacement from the previous and next reports of its session; reports alone in their session, which provide no evidence, receive the median score;
  \item ablations: fingerprint features only ($\mathcal{F}_{\mathrm{FP}}$), with and without \ac{RSRP}, the proposed features without \ac{RSRP}, geo-radio features only, and all features plus $|\mathcal{P}_\ell|$, a proxy of \ac{GNSS} availability.
\end{itemize}

\section{Results}\label{sec:results}

We ask how much of an area \ac{GNSS}-accurate reports alone cover (Section~\ref{sec:res-data}); how accurate the maps are on one day, against the baselines, with operating points selected on another (Sections~\ref{sec:res-select} and~\ref{sec:res-scanner}); why maps built from all reports are distorted (Section~\ref{sec:res-anatomy}); and whether the conclusions are robust (Section~\ref{sec:res-robust}). Qualitative examples close the section.

\begin{figure*}[t]
\centering
\includegraphics[width=0.85\textwidth]{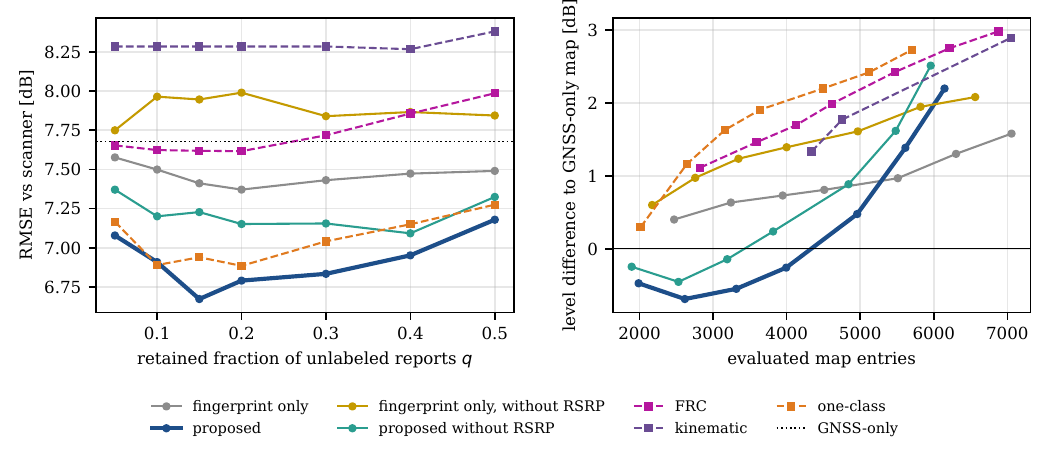}
\caption{Selection on 2 October 2025. Left: map RMSE versus the retained fraction $q$. Right: level difference versus number of map entries, for $q$ from 0.05 (left) to 0.5 (right).}\label{fig:qcurve}
\end{figure*}

\begin{table*}[t]
\centering
\caption{Map accuracy on 4 June 2025 against the scanner ($L=\SI{20}{m}$), parameters selected on 2 October 2025. Values: estimate $\pm$ half-width of the \SI{95}{\percent}~block-bootstrap CI. Reports: reports in map entries with at least $n_{\min}$ reports (soft filter: sum of their weights).}\label{tab:june}
\begin{tabular}{@{}llrrccc@{}}
\toprule
Method & $q$ & Reports & Map entries & RMSE [dB] & Level difference [dB] & P90 $|e|$ [dB] \\
\midrule
All reports & -- & 9.63\,M & 10200 & 8.65 $\pm$ 0.56 & $+3.86$ $\pm$ 0.55 & 14.37 \\
GNSS-only, $\tau=\SI{5}{m}$ & -- & 0.43\,M & 2201 & 7.13 $\pm$ 0.59 & 0 & 11.60 \\
GNSS-only, $\tau=\SI{50}{m}$ & -- & 0.85\,M & 3141 & 7.46 $\pm$ 0.69 & $-0.54$ $\pm$ 0.92 & 12.23 \\
Trace-based filter~\cite{sanchezmartin2023tmc} & -- & 0.86\,M & 3058 & 7.40 $\pm$ 0.69 & $-0.45$ $\pm$ 0.95 & 12.02 \\
\ac{FRC} & 0.20 & 2.28\,M & 5019 & 7.78 $\pm$ 0.75 & $+2.19$ $\pm$ 0.91 & 12.62 \\
One-class (Isolation Forest) & 0.20 & 2.34\,M & 3894 & 6.91 $\pm$ 0.55 & $+1.81$ $\pm$ 0.58 & 11.63 \\
Kinematic plausibility & 0.40 & 4.18\,M & 5004 & 8.34 $\pm$ 0.72 & $+1.46$ $\pm$ 0.68 & 13.92 \\
\midrule
Ablation: fingerprint only & 0.20 & 2.18\,M & 5257 & 7.46 $\pm$ 0.72 & $+1.54$ $\pm$ 0.81 & 12.08 \\
Ablation: fingerprint only, without RSRP & 0.05 & 0.86\,M & 2826 & 7.96 $\pm$ 0.88 & $+1.08$ $\pm$ 1.22 & 13.09 \\
Ablation: geo-radio only & 0.15 & 1.87\,M & 3323 & 6.92 $\pm$ 0.52 & $+1.53$ $\pm$ 0.58 & 11.32 \\
Ablation: proposed without RSRP & 0.40 & 4.25\,M & 5666 & 7.03 $\pm$ 0.63 & $+1.98$ $\pm$ 0.58 & 11.47 \\
Ablation: with GNSS-availability proxy & 0.15 & 1.86\,M & 3348 & 6.76 $\pm$ 0.68 & $+0.38$ $\pm$ 0.96 & 11.08 \\
\midrule
Proposed & 0.15 & 1.85\,M & 3648 & 6.66 $\pm$ 0.56 & $+0.29$ $\pm$ 0.67 & 11.04 \\
Proposed, trained on 2 Oct. & 0.15 & 1.85\,M & 3636 & 6.68 $\pm$ 0.49 & $-0.05$ $\pm$ 0.57 & 11.20 \\
Proposed, soft ($T=0.05$) & 0.10 & 1.61\,M & 3849 & 6.37 $\pm$ 0.57 & $+0.78$ $\pm$ 0.58 & 10.33 \\
\bottomrule
\end{tabular}
\end{table*}

\subsection{Characteristics of the MDT Data}\label{sec:res-data}
We first quantify how scarce reliable positioning information is on 4 June. A session is the set of reports sharing a call identifier. In the first half hour of one long session (Fig.~\ref{fig:sessions}(a)), the receiver switches on about every ten minutes, and each burst starts with ellipses of tens to hundreds of meters, which shrink below \SI{5}{m} within seconds as satellites are acquired; between bursts, positions carry no accuracy information.
Over the whole day (Fig.~\ref{fig:sessions}(b)), only \SI{5.3}{\percent} of the reports are \ac{GNSS}-accurate and \SI{8.3}{\percent} are \ac{GNSS}-located with a larger ellipse; \SI{4.1}{\percent} have no ellipse but belong to a session with a \ac{GNSS} position, and the remaining \SI{82.3}{\percent} to sessions without any. Sessions are short (median: two reports, \SI{5}{s}), and only \SI{9.9}{\percent} contain a \ac{GNSS}-located report, so for most reports not even the session reveals the accuracy of the position.
This scarcity limits \ac{GNSS}-only maps. With \SI{20}{m} pixels, \ac{GNSS}-accurate reports populate \num{134464} map entries (median: two reports per entry), and only \SI{1.0}{\percent} reach the 36 reports of Section~\ref{sec:mdt-implications}; all reports populate \num{820624} entries, \SI{7.8}{\percent} of which reach 36. Dense single-day maps thus require recovering reliable reports among the unlabeled ones.

\subsection{Selection of the Operating Point}\label{sec:res-select}
Each score-based method retains a fraction $q$ of unlabeled reports, selected per method on 2 October (Fig.~\ref{fig:qcurve}): left, the \ac{RMSE} against the scanner versus $q$; right, the number of map entries and the level difference $\bar e$, zero for the \ac{GNSS}-only map by construction. A useful selection adds map entries (moves right) while keeping $\bar e$ close to zero.
The proposed method has the lowest \ac{RMSE} for every $q$ except $q=0.10$, where one-class detection is \SI{0.02}{dB} lower, with its minimum at $q=0.15$. It alone stays within \SI{0.7}{dB} of the \ac{GNSS} level up to about \num{5000} map entries, whereas baselines and ablated variants drift upwards as they retain more reports. The selected configurations, $q=0.15$ for the proposed method, the best $q$ of each baseline, and $q=0.10$, $T=0.05$ for the soft variant (Section~\ref{sec:selection}), are applied unchanged to 4 June.

\subsection{Map Accuracy Against the Scanner Reference}\label{sec:res-scanner}
Table~\ref{tab:june} reports the central experiment: the accuracy and coverage of each map on 4 June, with parameters fixed on 2 October.
Three findings emerge. First, the \ac{GNSS}-only map is accurate but small: \SI{7.13}{dB} \ac{RMSE} on only \num{2201} map entries. Relaxing the threshold to \SI{50}{m}, or adding the reports logged up to one minute after a \ac{GNSS} position~\cite{sanchezmartin2023tmc}, adds entries but increases the error, since these positions are less accurate. Second, the map built from all reports covers \num{10200} entries, but its level lies \SI{3.9}{dB} above the \ac{GNSS}-only map and its \ac{RMSE}, \SI{8.65}{dB}, is the largest. Third, the proposed filter covers \num{3648} entries, \SI{66}{\percent} more than \ac{GNSS}-only filtering, with 4.3 times more reports, and over the whole study area (no scanner needed) \num{104206} entries with at least three reports, against \num{48563}. Its \ac{RMSE} drops to \SI{6.66}{dB}, and its level differs from the \ac{GNSS}-only map by a non-significant \SI{0.29}{dB}. The model trained on 2 October performs the same, so no retraining is needed. The soft variant reaches the lowest \ac{RMSE}, \SI{6.37}{dB}, but with a small, significant level difference of \SI{+0.78}{dB}; since the filter should extend \ac{GNSS}-anchored maps without shifting their level, the hard filter remains the main configuration.

The three baselines retain as many reports or more, but lift the level by 1.5 to \SI{2.2}{dB}. They accept reports that look plausible in isolation, with a fingerprint compatible with some position (\ac{FRC}), a typical radio vector (one-class) or a smooth trajectory (kinematic), many of which belong to the population that overestimates \ac{RSRP} (Section~\ref{sec:res-anatomy}). One-class detection, with the same features but learned from the positives alone, is the closest in \ac{RMSE}; its level difference of \SI{1.8}{dB} shows the benefit of also learning from the unlabeled reports.
On the map entries shared with each method, so that coverage does not affect the comparison (Table~\ref{tab:paired}), the proposed filter is significantly more accurate than \ac{GNSS}-only filtering (\SI{-0.67}{dB} and \SI{-0.59}{dB} with $\tau=5$ and \SI{50}{m}), the trace-based filter (\SI{-0.59}{dB}) and the kinematic filter (\SI{-0.50}{dB}). Against \ac{FRC}, its \SI{0.32}{dB} advantage is supported by the bootstrap but not by the block-level test ($p=0.10$); against one-class detection (\SI{-0.17}{dB}) and against all reports, the \ac{RMSE} difference is not significant. On common entries, the map built from all reports averages more reports and is less dispersed (error standard deviation \SI{6.27}{dB} against \SI{6.66}{dB}; correlation with the scanner 0.77 against 0.74), but its level is shifted, and Section~\ref{sec:res-anatomy} shows that this shift is a distortion, not a property of the radio field.

\begin{table}[t]
\centering
\caption{Paired comparison on common map entries (4 June 2025): $\Delta$RMSE, proposed minus each method (estimate $\pm$ half-width of the \SI{95}{\percent}~CI), and Wilcoxon $p$-value over \SI{500}{m} blocks.}\label{tab:paired}
\begin{tabular}{@{}lrcc@{}}
\toprule
Method & Entries & $\Delta$RMSE [dB] & $p$ \\
\midrule
GNSS-only, \SI{5}{m} & 2201 & $-0.67$ $\pm$ 0.14 & $<10^{-5}$ \\
GNSS-only, \SI{50}{m} & 2728 & $-0.59$ $\pm$ 0.17 & $<10^{-3}$ \\
Trace-based~\cite{sanchezmartin2023tmc} & 2704 & $-0.59$ $\pm$ 0.15 & $<10^{-3}$ \\
\ac{FRC} & 3178 & $-0.32$ $\pm$ 0.18 & 0.096 \\
One-class & 3101 & $-0.17$ $\pm$ 0.18 & 0.372 \\
Kinematic & 3061 & $-0.50$ $\pm$ 0.17 & 0.001 \\
All reports & 3648 & $-0.11$ $\pm$ 0.22 & 0.086 \\
\bottomrule
\end{tabular}
\end{table}

\begin{figure*}[t]
\centering
\includegraphics[width=0.85\textwidth]{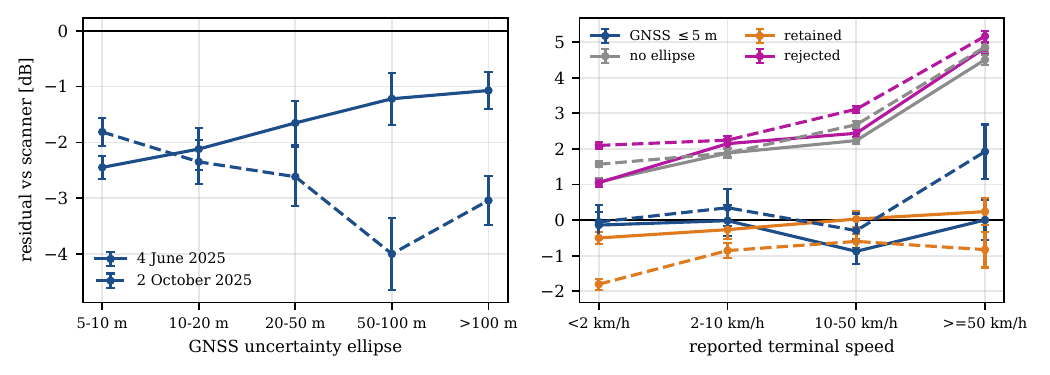}
\caption{Mean residual of report RSRP against the scanner map ($\beta$ removed, \SI{95}{\percent}~CIs) by ellipse size (left) and reported speed (right, reports with a speed field). Solid: 4 June; dashed: 2 October 2025.}\label{fig:anatomy}
\end{figure*}

\begin{table}[t]
\centering
\caption{Mean residual [dB] of report RSRP against the scanner map (offset $\beta$ removed).}\label{tab:anatomy}
\begin{tabular}{@{}lrr@{}}
\toprule
Reports & 4 June & 2 Oct. \\
\midrule
GNSS-located, ellipse $\le\SI{5}{m}$ & 0.00 & 0.00 \\
GNSS-located, 5--\SI{10}{m} & $-$2.45 & $-$1.81 \\
GNSS-located, 10--\SI{20}{m} & $-$2.12 & $-$2.35 \\
GNSS-located, 20--\SI{50}{m} & $-$1.65 & $-$2.62 \\
GNSS-located, 50--\SI{100}{m} & $-$1.22 & $-$4.00 \\
GNSS-located, $>\SI{100}{m}$ & $-$1.07 & $-$3.04 \\
No ellipse, 5--\SI{15}{s} after a GNSS position & $-$0.68 & $-$1.24 \\
No ellipse, 15--\SI{60}{s} after a GNSS position & $+$0.29 & $-$1.03 \\
No ellipse, session without GNSS & $+$2.39 & $+$2.56 \\
\midrule
Unlabeled, retained by the filter & $-$0.35 & $-$1.32 \\
Unlabeled, rejected by the filter & $+$2.55 & $+$2.96 \\
\bottomrule
\end{tabular}
\end{table}

\subsection{Anatomy of the Distortion of Unfiltered Maps}\label{sec:res-anatomy}
To explain the \SI{3.9}{dB} excess of the map built from all reports over the \ac{GNSS}-only map, we compute the residual of each report, i.e., its \ac{RSRP} minus the scanner value of its map entry and the common offset $\beta$. With correct positions, any group would average about zero, so we compare groups that see the same radio field but differ in position quality: Table~\ref{tab:anatomy} lists the mean residual of each group, and Fig.~\ref{fig:anatomy} its variation with ellipse size and terminal speed.

\emph{Inaccurate \ac{GNSS} positions lead to underestimation.} Among \ac{GNSS}-located reports (upper part of Table~\ref{tab:anatomy}, left panel of Fig.~\ref{fig:anatomy}), all from sessions with active \ac{GNSS}, every class with an ellipse above \SI{5}{m} has a negative mean residual, between \SI{-1.1}{} and \SI{-4.0}{dB}, on both days. Large ellipses typically arise indoors or in obstructed places, where reception is poor and the signal attenuated, and these measurements are attributed to nearby outdoor pixels (Section~\ref{sec:mdt-implications}). The magnitude does not follow the ellipse size consistently (above \SI{100}{m}, it shrinks to \SI{-1.1}{dB} on 4 June and grows to \SI{-4.0}{dB} on 2 October), because large ellipses mix attenuated indoor measurements with arbitrarily displaced positions, whose effect has no fixed sign; we thus rely on the sign of these residuals, not their trend.

\emph{Sessions without \ac{GNSS} lead to overestimation.} Reports from sessions that never contain a \ac{GNSS} position, \SI{82}{\percent} of the total, have a mean residual of \SI{+2.4}{dB} and \SI{+2.6}{dB} on the two days, which alone explains the higher level of the map built from all reports. To tell whether this offset stems from the radio field or from the positions, we use the horizontal speed (Section~\ref{sec:mdt-content}), present in about \SI{27}{\percent} of the reports without ellipse and \SI{37}{\percent} of the \ac{GNSS}-accurate ones. The residual of reports without ellipse (gray in Fig.~\ref{fig:anatomy}, right) grows from about \SI{+1}{dB} for static terminals to about \SI{+4.5}{dB} above \SI{50}{km/h}, whereas that of \ac{GNSS}-accurate reports (blue) stays within \SI{1}{dB} of zero, except above \SI{50}{km/h} on 2 October (\SI{+1.9}{dB} on about 400 reports, wide \ac{CI}). The same growth appears against the \ac{GNSS}-only map instead of the scanner (\SI{+0.1}{} to \SI{+4.1}{dB} on 4 June, \SI{+0.3}{} to \SI{+4.2}{dB} on 2 October), so it is not caused by the vehicular scanner setup. As the \ac{RSRP} of a cell in a pixel cannot increase with the speed of the measuring terminal (vehicle penetration losses would even decrease it), this growth reveals positions that become coarser or more outdated with motion, such as cached or network-based estimates.

\emph{The proposed score separates the two populations.} Among the unlabeled reports (lower part of Table~\ref{tab:anatomy}; orange and purple in Fig.~\ref{fig:anatomy}), those retained by the filter have mean residuals of \SI{-0.35}{} and \SI{-1.32}{dB} on the two days and a much flatter speed profile, whereas the rejected ones carry the whole speed-dependent overestimation, up to about \SI{+5}{dB}. The filter achieves this without access to the speed or to any \ac{GNSS} field.

\subsection{Robustness of the Results}\label{sec:res-robust}
\begin{figure*}[t]
\centering
\includegraphics[width=0.92\textwidth]{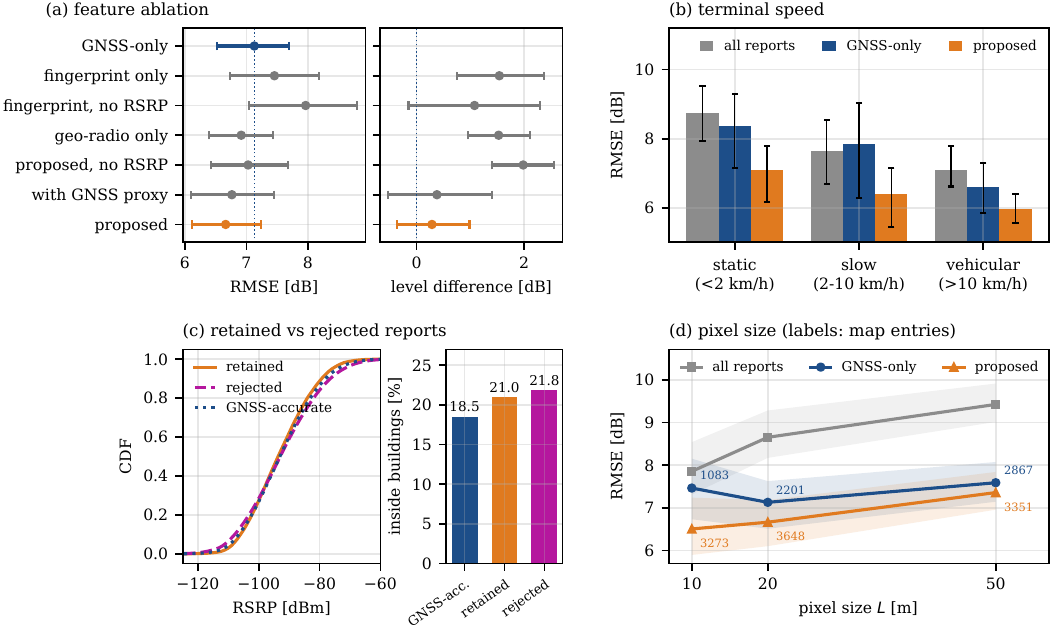}
\caption{Robustness on 4 June 2025, with \SI{95}{\percent}~CIs. (a) RMSE and level difference of ablated variants (dotted: GNSS-only map). (b) RMSE by terminal speed. (c) RSRP distribution and share of positions inside building footprints for retained and rejected unlabeled reports and of GNSS-accurate reports. (d) RMSE versus pixel size; labels give the number of map entries.}\label{fig:robust}
\end{figure*}

We now test how these results depend on the features, mobility, resolution and reference, and check that the filter does not favor particular reports (Fig.~\ref{fig:robust}).

\emph{Which features matter?} Under the same protocol (Section~\ref{sec:baselines}), fingerprint features alone add many reports but lift the level by \SI{1.5}{dB} without improving on \ac{GNSS}-only filtering, and geo-radio features alone also lift the level (Fig.~\ref{fig:robust}(a)). Only their combination is both accurate and level-preserving: the fingerprint describes the radio conditions of the terminal, and the geo-radio features check them against the reported position. Removing the \ac{RSRP} values degrades the result. Selecting on \ac{RSRP} does not, however, merely pull the retained reports toward the level of the positives, against which $\bar e$ is measured: retained and rejected reports have practically the same \ac{RSRP} distribution (Fig.~\ref{fig:robust}(c)), so the \ac{RSRP} values help, together with the geo-radio features, to recognize reports consistent with their position. The \ac{GNSS}-availability proxy $|\mathcal{P}_\ell|$ brings no gain; as $\phi_1$ and $\phi_3$ partly encode it, this alone does not show that the model ignores \ac{GNSS} availability, but retained reports are not more often outdoors than rejected ones (see below). Consistently, permutation importance ranks first the \ac{TA} consistency $\phi_2$, then the serving-cell \ac{RSRP}, $\phi_1$, the \ac{PHR} and $\phi_3$. Session-grouped folds for the geo-radio statistics give comparable accuracy (score rank correlation 0.91; on 4 June, \SI{6.60}{dB} and \SI{+0.42}{dB} at the selected $q=0.20$), so random folds do not inflate the results.

\emph{Does the gain depend on mobility?} Since the distortion grows with speed, we evaluate the maps separately for static, slow and vehicular terminals (Fig.~\ref{fig:robust}(b)); the two vehicular classes of Fig.~\ref{fig:anatomy} are merged, because above \SI{50}{km/h} the \ac{GNSS}-only map has too few entries. The proposed map is the most accurate in every class: \SI{7.08}{dB} against \SI{8.37}{dB} for the \ac{GNSS}-only map for static terminals, \SI{6.40}{} against \SI{7.86}{dB} at 2--\SI{10}{km/h}, and \SI{5.97}{} against \SI{6.61}{dB} above \SI{10}{km/h}. For vehicular terminals, the \ac{GNSS}-only map itself lies \SI{1.1}{dB} below its overall level, consistent with the time misalignment between position and measurement described in Section~\ref{sec:mdt-gnss}; the proposed map shows no such shift.

\begin{figure*}[t]
\centering
\includegraphics[width=0.72\textwidth]{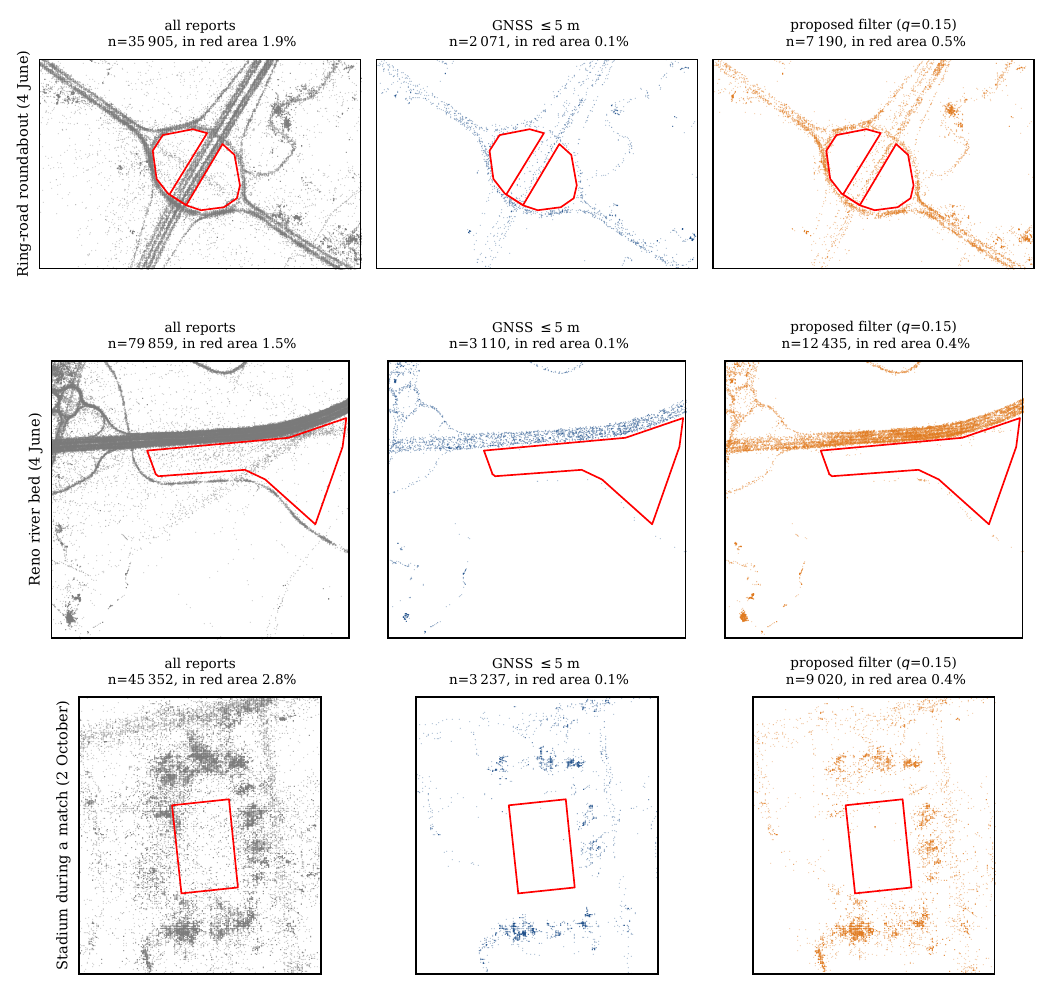}
\caption{All (left), GNSS-accurate (center) and retained (right) reports in three areas with an implausible region (red). Panels report the number of reports and the share inside the region.}\label{fig:qual}
\end{figure*}

\emph{Does the filter favor particular reports?} Retained and rejected unlabeled reports have practically the same \ac{RSRP} distribution (medians $-93$ and $-92$\,dBm) and share of positions inside building footprints (\SI{21.0}{\percent} and \SI{21.8}{\percent}; Fig.~\ref{fig:robust}(c)), as well as similar \ac{TA} distance and \ac{PHR} (Kolmogorov--Smirnov statistics at most 0.05). The filter is thus neither an outdoor nor a strong-signal selector, and only mildly prefers static terminals, whose positions drift less after the last \ac{GNSS} measurement.

\emph{Does the result depend on the resolution?} With pixel sizes from 10 to \SI{50}{m} (Fig.~\ref{fig:robust}(d)), the proposed map is always the most accurate. Its advantage is largest at \SI{10}{m}, \SI{6.51}{dB} against \SI{7.46}{dB} with three times more map entries, where \ac{GNSS}-only maps are sparsest, and smallest at \SI{50}{m}, where each \ac{GNSS}-only pixel already aggregates many reports. The ranking also holds with positives defined by $\tau=10$ or \SI{20}{m}, and the level of the proposed map remains within \SI{0.4}{dB} of the \ac{GNSS}-only map in all cases. With $n_{\min}=3$, most of the error is sampling noise; with $n_{\min}=10$ the advantage widens (\SI{5.98}{dB} against \SI{7.52}{dB} for the \ac{GNSS}-only map and \SI{7.60}{dB} for all reports).

\emph{Can $q$ be chosen without the scanner?} The level difference between filtered and \ac{GNSS}-only maps can be computed from \ac{MDT} data alone over the whole area. On 2 October it stays within \SI{0.2}{dB} up to $q=0.3$ and grows beyond. The largest $q$ within \SI{0.1}{dB}, $q=0.20$, yields on 4 June an \ac{RMSE} of \SI{6.65}{dB}, a level difference of \SI{+0.43}{dB} and \num{4177} map entries, as accurate as the scanner-based choice, so deploying the filter needs no reference campaign.

\emph{Can the filter work without local \ac{GNSS}-accurate reports?} If the \ac{GNSS}-accurate reports of each spatial fold are hidden from training and from the geo-radio statistics and used as reference, the retained reports of the fold differ from them by about \SI{2}{dB}: without local positives the geo-radio features are missing, and the filter degrades to the fingerprint-only variant, which lifts the level similarly (Table~\ref{tab:june}). The method thus needs local \ac{GNSS}-accurate reports as anchors of the level and of the geo-radio features, which limits its use where they are very few.

\subsection{Qualitative Examples}\label{sec:res-qual}
Fig.~\ref{fig:qual} shows three areas containing a region where terminals are implausible: the inside of a ring-road roundabout, the Reno river bed next to the ring road, and a stadium pitch during a football match. All reports also populate these regions; \ac{GNSS}-accurate reports avoid them but are sparse; retained reports are dense and largely avoid them. The filter keeps 2.8 to 4 times more reports than \ac{GNSS}-only filtering and, with respect to all reports, cuts the share inside the implausible regions by 4 to 7 times, e.g., from \SI{2.83}{\percent} to \SI{0.42}{\percent} at the stadium. Since scores are computed out of spatial fold (Section~\ref{sec:pu}), each area was scored by a model trained without it.

\section{Discussion}\label{sec:discussion}

\textit{Implications for network operation.} Maps built from all \ac{MDT} reports are biased, not only noisy: the bias depends on how positions are obtained and on terminal speed, and averaging more reports cannot remove it. Such maps overstate the \ac{RSRP} where vehicular traffic dominates, as on ring roads and arterial streets, and may hide coverage weaknesses and mislead automated \ac{MDT}-driven optimizers, e.g., \ac{DRL}-based tilt optimization~\cite{skocaj2022comcom}. The proposed filter preserves the level of \ac{GNSS}-accurate reports with maps dense enough to be refreshed from a single day of data.

\textit{Scope of the method.} The method extends, rather than replaces, \ac{GNSS}-anchored maps, whose \ac{GNSS}-accurate reports remain the level reference. Using fewer reports than an unfiltered map, it has a higher sampling error where data are abundant. All reports may suffice for relative spatial patterns at coarse resolution; when absolute levels matter, as for coverage holes, cell-edge planning and regulatory maps, the filtered map is preferable, also as input to interpolation that accounts for location uncertainty.

\textit{Limitations.} Since the absolute \ac{MDT}-scanner offset is unknown (Section~\ref{sec:metrics}), maps were compared relative to each other and the distortion was inferred from within-group comparisons of reports. 
% The parameters were selected on October data against a scanner campaign carried out four months earlier: network changes in between may have made the selection less accurate, but cannot bias the evaluation on 4 June.
The parameters were selected on October data against the scanner reference, collected four months earlier and also used for the evaluation on 4 June. Network changes in between may have made the selection less accurate, and the shared reference makes it not fully independent of the evaluation; however, only the feature set, $q$ and $T$ are selected, and choosing $q$ without the scanner (Section~\ref{sec:res-robust}) gives practically the same accuracy.
Moreover, labeled positives are a biased sample of reliable reports, because \ac{GNSS} availability depends on the environment~\cite{bekker2019sar,kato2019pubias}; we therefore used the \ac{PU} score only for ranking and validated every choice through map errors, and the retained reports show no outdoor or strong-signal bias. Finally, the study covers one operator, one city and \ac{LTE}. The features use only fields of every immediate \ac{MDT} report, with counterparts in \ac{NR} \ac{MDT}; their use in \ac{NR}, with beam-level measurements and a different \ac{TA} granularity, and in other cities remains to be assessed.

\section{Conclusion}\label{sec:conclusion}
We showed that, against an independent scanner reference and relative to accurately positioned reports, maps built from all \ac{MDT} reports suffer two distortions of opposite sign: \ac{GNSS} positions with large uncertainty underestimate \ac{RSRP}, whereas reports from sessions that never obtain a \ac{GNSS} position, the large majority, overestimate it by an amount growing with terminal speed, which reveals unreliable positions rather than a property of the radio field. We cast the recovery of reliably positioned reports as \ac{PU} learning with geo-radio consistency features. Selected on one day and applied to another, the method yields coverage estimates for substantially more map entries than \ac{GNSS}-only filtering, with lower error and the same reference level. It is more accurate than trace-based and kinematic filters and at least as accurate as fingerprint-based and one-class alternatives, transfers across days without retraining, favors neither outdoor nor strong-signal reports, and is light enough to run in the collection chain. Future work will measure the absolute \ac{MDT}-scanner gap with time-synchronized test terminals and extend the evaluation to other cities and \ac{NR}.

\appendices
\section{Implementation and Data Processing}\label{app:impl}

Reported and scanner positions are projected onto universal transverse Mercator coordinates (zone 32N, in meters) and assigned to square pixels. The scanner logs, parsed from the vendor export format, are restricted to the operator's cells through the mobile country and network codes. Scanner and \ac{MDT} cells are matched through the \ac{ECGI}, computed for the scanner as 256 times the \ac{eNB} identifier plus the local cell identifier. In the 4 June dataset, neighbor cells beyond the first were available only as values $v\in[0,1]$ normalized over their reporting ranges. They were mapped back exactly to dBm through the \ac{RSRP} reporting grid~\cite{3gpp36133}, i.e., $\mathrm{round}(97v)-140$, and to \acp{ECGI} through a lookup table built and verified on the first neighbor, available in both forms.

The \ac{HGB} classifier (learning rate 0.08, at most 63 leaves, 300 iterations with early stopping, balanced class weights) is trained on at most $2\cdot10^6$ reports, including all positives. The other settings, given in the text, are $\tau=\SI{5}{m}$, $L=\SI{20}{m}$, $n_{\min}=3$, geo-radio pixels of \SI{50}{m}, five random folds for the geo-radio statistics and five spatial folds of \SI{1}{km} blocks for scoring. Only the feature set, $q$ and $T$ are selected from data (on 2 October); all other values were fixed a priori.
The method is implemented in Python with scikit-learn, pandas, and GeoPandas. %The code, available at the repository given in Section~\ref{sec:intro}, includes a generator of synthetic reports, which reproduces the positioning mechanisms described in Section~\ref{sec:mdt-gnss}, and a parser for the scanner exports.

\bibliographystyle{IEEEtran}
\bibliography{refs}

\end{document}